\documentclass[preprint,12pt,authoryear]{elsarticle}
\newif\ifblind
\blindfalse 

\usepackage{amssymb,amsmath}
\usepackage[hidelinks]{hyperref}
\usepackage[margin=2.54cm]{geometry}

\usepackage{cleveref}
\usepackage{siunitx}
\usepackage{graphicx, float}
\usepackage{subcaption}
\usepackage{multirow}
\usepackage{url}
\usepackage[ruled,vlined, linesnumbered]{algorithm2e}
\usepackage{placeins}
\usepackage{orcidlink}

\journal{Expert Systems with Applications}

\begin{document}

\begin{frontmatter}



\title{Improved Ultra-Wideband-Based Positioning in a Forest Through Resource-Constrained Range Error Mitigation} 


\author[fgi]{Wille Sepp{\"a}l{\"a}} 
\ead{wille.seppala@nls.fi}
\author[fgi]{Zuoya Liu\corref{zyl}}
\ead{zuoya.liu@nls.fi}
\cortext[zyl]{Corresponding author}
\author[fgi]{Harri Kaartinen}
\ead{harri.kaartinen@nls.fi}
\author[fgi,aaltobe]{Antero Kukko}
\ead{antero.kukko@nls.fi}
\author[fgi,aaltobe]{Juha Hyypp{\"a}}
\ead{juha.hyyppa@nls.fi}
\author[cuhksz]{Ruizhi Chen}
\ead{chenruizhi@cuhk.edu.cn}
\affiliation[fgi]{organization={Department of Remote Sensing and Photogrammetry, Finnish Geospatial Research Institute FGI},
            city={Espoo},
            postcode={02150}, 
            country={Finland}}
            
\affiliation[aaltobe]{organization={Department of Built Environment, School of Engineering, Aalto University},%
            city={Espoo},
            postcode={P.O. Box 11000, FI-00076},
            country={Finland}}
            
\affiliation[cuhksz]{organization={School of Data Science/School of Artificial Intelligence, The Chinese University of Hong Kong},%
            city={Shenzhen},
            postcode={518172},
            country={China}}
            
\begin{abstract}
Ultra-wideband (UWB) technology enables low-cost, high-availability and precise short-range ranging and positioning in forests, such as individual tree mapping, but its accuracy degrades in poor ranging conditions caused by tree trunks and branches obstructing the direct signal path. This paper presents an approach to improve UWB positioning accuracy in a forest environment through range error mitigation. It involves supervised training of extreme gradient tree boosting models and convolutional neural networks both in detecting NLoS conditions and in estimating range error based on the channel impulse response. We trained these models on forest data, which were then combined in error mitigation pipelines. In addition, we mitigate the hardware-related ranging bias of the transceiver in line-of-sight conditions. To enable inference on-board UWB devices, we restrict the design to lightweight models. Ultimately, the developed models for error mitigation were evaluated in both static and dynamic positioning settings, and mitigation was shown to improve the root-mean-squared error by 20--25\% and mean absolute error by 22--27\% depending on tag dynamics. Thus, mitigation methods previously applied in indoor environments can also be used in forests to improve UWB-based ranging and positioning accuracy. 
\end{abstract}


\begin{highlights}
\item We improved positioning accuracy in both static and dynamic positioning experiments
\item Corrective performance generalized well to a separate forest test site
\item Even lightweight models yield substantial improvements in ranging and positioning
\item Efficacy of learning-based ultra-wideband error mitigation extends to forest settings
\end{highlights}


\end{frontmatter}



\section{Introduction}
Ultra-wideband (UWB) technology has recently been proposed as a low-cost, precise, and efficient positioning solution for mobile targets and tree mapping in forests \citep{liu2025uwb, liu2026tree}, serving as a strong complement to other positioning and field measurement methods, such as global navigation satellite systems (GNSS) and laser scanning. In forests, environmental complexity and canopy-induced signal obstruction impede positioning. There, positioning by GNSS suffers reduced accuracy and signal outage risks, with meter-level expected positioning accuracy (in the sense of root-mean-squared-error, RMSE) \citep{naesset2008performance, GNSSinForests}. 

Over the past decade, laser scanning-based technologies \citep{ForestInvAirborneLiDAR, RSforForestInventory} have been widely researched for forest inventories due to its high precision and capability for 3D mapping, offering scalability and versatility through different mounting media, such as backpacks, tripods, harvesters and aircraft. Approaches combining lidar, GNSS and inertial measurement units through simultaneous localization and mapping (SLAM) have also reported sub-meter positioning accuracies under the canopy \citep{faitli2024integration}. However, SLAM suffers from drift accumulation over long trajectories, and the repetitive structure of forests can cause feature mismatches and loop-closure failures. Moreover, high equipment costs and complexity of data processing limit the accessibility of these approaches for routine forest inventories. 

UWB positioning is well-regarded in the context of indoor positioning systems, for instance, due to its high accuracy \citep{santamaria2025machine}, robustness to interference, low cost and high scalability. High bandwidth and short pulse duration enable precise centi- to decimeter scale ranging accuracy in good conditions, for instance with the popular Qorvo DW1000 UWB chip exhibiting a time-of-arrival-based ranging accuracy with a standard deviation of $\pm 5\,\text{cm}$ in line-of-sight (LoS) conditions when antenna delays are calibrated and the double-sided two-way ranging algorithm is used \citep{liu2024uwbAntennaCalibration}. Based on these properties, UWB-based solution has been proven to be a promising candidate for high-availability and precise short-range ranging and positioning in forests \citep{liu2025uwb}. Compared with SLAM-based methods, UWB enables positioning with simpler equipment and operation that is less reliant on GNSS. Moreover, since each position is estimated from absolute distance measurements to fixed anchors, UWB-based positioning does not suffer from drift accumulation over time. 

However, in obstructed conditions multipath propagation and non-line-of-sight (NLoS) effects reduce the accuracy of UWB-based ranging. These obstruct and attenuate the direct path signal \citep{santamaria2025machine}, reducing its resolution in favor of multipath components. These effects are particularly severe in forests, where tree trunks of varying diameters, branches and foliage frequently block the line of sight between devices, resulting in NLoS conditions that are both pervasive and highly variable in severity. To alleviate these effects, range error mitigation approaches have been applied to UWB positioning, mainly in indoor environments. For instance, some focused on detecting NLoS conditions or directly estimating range error (or both) based on the channel impulse response (CIR) and other ranging metadata \citep{santamaria2025machine}. 

To our knowledge, such mitigation approaches have not been investigated in a forest environment. Because of known challenges in generalization ability of trained models across different environments \citep{santamaria2025machine}, existing mitigation solutions developed for indoor positioning are expected to have limited applicability in a forest environment. 

\textbf{Our contributions.}
In this paper, we apply range error mitigation methods consisting of NLoS detectors (classifiers) and range error estimators trained in a supervised manner on data collected from a forest test site. Model development was guided by the goal for lightweight models adaptable for inference on-board the UWB device. Furthermore, we also extend range error estimation to LoS conditions, where the utilized DW1000 UWB transceiver exhibits a ranging bias dependent on received signal strength (RSS) \citep{aps2024sourcesoferror}. To estimate this bias, we performed separate referencing. We evaluate trained NLoS classification and range error estimation models separately on their respective tasks on test data, and combine them in mitigation schemes that we evaluate in both a static and dynamic positioning application. 

\textbf{Outline.} This paper is structured as follows. 
\Cref{sec:related-work} discusses related literature from aspects of training datasets and range error estimation and mitigation. \Cref{sec:materials-methods} presents data collection, the model development procedure and evaluation methods. Results of the evaluation, obtained in terms of NLoS classification, range error estimation, positioning and model resource constraints are given in \cref{sec:results}. Finally, the results are reviewed in \cref{sec:discussion} and summarized in \cref{sec:conclusions}.

\section{Related Work} \label{sec:related-work}
In UWB-based ranging and positioning, a \textit{tag} device is positioned relative to stationary \textit{anchor} devices. We focus on ranging exchanges that measure signal time-of-flight (ToF), in turn yielding the range, i.e.\@ tag--anchor distance. As is common in the literature, we model range error as
\begin{equation}
    \hat{d} = d + \Delta d, \label{eq:range-error-model}
\end{equation}
where $\hat{d}$ and $d$ denote measured and true range, and $\Delta d$ range error. $\Delta d$ can depend on several factors, such as clock drift, hardware biases, and poor ranging conditions \citep{aps2024sourcesoferror}. Mitigating range error implies first estimating $\Delta d$, whereby the corrected range $\hat{d} - \Delta d$ is expected to estimate $d$ better than $\hat{d}$.

To improve positioning accuracy through range error mitigation, a common approach has centered around solutions for intermediate tasks: NLoS detection or direct range error estimation (or both) \citep{santamaria2025machine}. During positioning, these approaches have relied on, e.g.\@, filtering out or down-weighing obstructed anchors and correcting range errors, particularly in NLoS conditions. As filtering out anchors, i.e.\@ omitting measurements, might hinder positioning in severely obstructed locations, there has been considerable focus towards range error estimation that enables correcting erroneous measurements.

\subsection{Datasets}
Several studies have approached these intermediate tasks from a supervised learning perspective; training classifiers or regressors on labeled datasets, such as those of \citet{bregar2018improving, bregar2023indoor, stocker2021performance, angarano2021robust}. Most of these datasets have been collected in indoor environments, such as hallways, offices, residences, and industrial sites, often using the DW1000. 

For NLoS classification, exchanges must be labeled in terms of ranging conditions, and this annotation is done manually by visual inspection. Manual annotation is prone to errors \citep{stocker2023applying,ember24rela}, as it can be difficult to assess the propagatory effects of obstructions. LoS conditions have usually required at most small objects between tag and anchor, whereas NLoS conditions have meant severe obstructions that block or at least severely attenuate the direct path signal. Some datasets also include a weak LoS class that serves as an intermediary between LoS and NLoS. There have however, been different ways to use the weak LoS class in training: \citet{stocker2021performance} omitted it from classifier training, whereas \citet{stocker2023applying} combined the weak- and non-LoS classes. 

While transceivers, such as the DW1000, estimate distance very accurately in LoS conditions, severe obstruction on the direct path can cause meter-level errors. For instance, the dataset by \citet{stocker2021performance} exhibits median range errors of roughly 20\,cm in weak LoS and 70\,cm in NLoS conditions, with the 90\textsuperscript{th} percentile error exceeding 2\,m in NLoS conditions. 

However, forest environments differ notably from indoors ones in the signal-propagation-sense in terms of reflective surfaces and obstructions. In forests, the ground provides the only major reflective surface (as opposed to floors, ceilings and walls), and understory vegetation and ground moisture affect its reflectiveness. Similarly to indoors, the obstructions expected in forests, where tree stems, foliage, and branches are predominant obstructions, vary greatly by size, type and spatial density. 

\subsection{Mitigation-Related Models and Results}
Overall, a variety of models, from simpler linear models and support vector machines to more complex deep neural networks, such as convolutional neural networks (CNNs), have been investigated for both NLoS classification and range error estimation \citep{santamaria2025machine}. 

In NLoS classification, \citet{ember23nlos} investigated different models (e.g.\@, linear, support vector, $k$-nearest neighbor, and decision tree classifiers) together with handcrafted CIR-based features on five different datasets, and the results indicated that top performance and effective feature sets both varied by dataset. For instance, top accuracies of roughly 89\% on datasets in \citet{bregar2016nlos,stocker2021performance}, whereas corresponding metrics where 78\% and 99\% for the datasets in \citet{angarano2021robust} and \citet{bregar2018improving}. 

In range error estimation, \citet{stocker2021performance} and \citet{angarano2021robust} reported top overall improvements to ranging accuracy of 36\% (RMSE) and 45\% (mean absolute error, MAE) respectively after error correction. In both of these, correction improved ranging accuracy substantially only in NLoS (and weak LoS) conditions. Similarly, many approaches to CIR-based error correction have emphasized correcting NLoS-related errors because these errors can manifest in the CIR. For instance, \citet{ember24rela} proposed a joint training scheme for NLoS classifiers and error estimator where the latter is trained only on exchanges with range errors exceeding a given threshold. 

In downstream tasks, such as positioning, range error mitigation improved accuracy by 77\% (RMSE, \citep{tran2022deepcir}) in an indoor and by 70\% (MAE, \citep{niu2023deep}) in a greenhouse environment. 

\subsection{Non-CIR-Based Range Error Estimation}
The previously mentioned models assume that range errors manifest in the CIR and other ranging metadata. However, \citet{stocker2023applying} also mitigated hardware-rooted \textit{RSS-dependent ranging bias} of the Qorvo DW1000 transceiver in LoS conditions. The correction approach relied on manufacturer documentation and estimating RSS based only on the measured range, as the DW1000 inaccurately estimates RSS as such. Other approaches have also been investigated, such as estimating bias as a function of the the first-path power level \citep{cano2022clock,shalaby2023calibration}. 

Ultimately, \citet{stocker2023applying} reported a 31\% improvement to the median absolute error in LoS conditions after bias correction. In addition, the NLoS-performance of XGBoost models trained in range error estimation was not affected by bias correction. These models largely failed to model RSS-dependent bias in LoS conditions, indicating that this error source might not predictably manifest in the CIR. 

Physically this can be motivated, for instance, by varying LoS conditions confounding the effect of RSS-dependent bias when training on data from LoS and NLoS conditions. That is, the receiver does not distinguish between distance- and obstruction-related attenuation. Therefore, correcting this bias is not a matter of global calibration, as it is poorly motivated and can increase range error \citep{stocker2023applying} in NLoS conditions.

\section{Material and Methods} \label{sec:materials-methods}
We present (i) correcting RSS-dependent ranging bias, (ii) collection of ranging data for model training and task-wise evaluation, (iii) methods for training NLoS classifiers and range error estimators, (iv) positioning algorithms used in experimental evaluation, and lastly (v) evaluation methods. 

In collecting ranging data, we configured UWB devices as follows. We calibrated the tag and anchor devices mentioned in \cref{sec:rss-bias,sec:ranging-ds} to a distance of 12.00\,m through antenna delay adjustment, and configured them to physical layer parameters given in \cref{tab:physical-layer-params}. The chosen parameters enabled a long effective operating range and robustness in ranging at the expense of higher air utilization and power consumption \citep{mohammadmoradi2018uwb}. 
All ranges measured with UWB were based on alternative double-sided two-way ranging \citep{neirynck2016alternative}. That is, signal ToF was computed as
\begin{equation}
    \text{ToF} = \frac{R_a R_t - D_aD_t}{R_a + R_t + D_a + D_t},
\end{equation}
where $R_t$ and $R_a$ respectively denote round-trip times measured on the tag and anchor, and $D_t$ and $D_a$ similarly denote reply delay times at the tag and anchor. 

\begin{table}[tbh]
    \centering
    \caption{UWB physical layer parameters used in data collection.}
    \label{tab:physical-layer-params}
    \setlength{\tabcolsep}{8pt}
    \renewcommand{\arraystretch}{1.25}
    \small
    \begin{tabular}{cc} \hline
        Parameter & Value \\
        \hline
        Channel & 5 \\
        Pulse repetition frequency & 16\,MHz \\
        Data rate & $\qty{110}{\kilo\bit\per\second}$ \\
        Preamble length & 2048 symbols \\ \hline
    \end{tabular}
\end{table}

\subsection{Correcting RSS-Dependent Ranging Bias} \label{sec:rss-bias}
The DW1000 transceiver reportedly exhibits a ranging bias in LoS conditions that depends on RSS and that is rooted in the leading-edge detection algorithm on the UWB chip \citep{aps2024sourcesoferror,sharp2009peak}. 
Disregarding variations in antenna heading and gain, distance-dependent attenuation largely determines RSS in LoS conditions, implying that RSS-bias can be modeled as a function of range. 

\begin{figure}[tbh]
    \centering
    \includegraphics[width=0.8\linewidth]{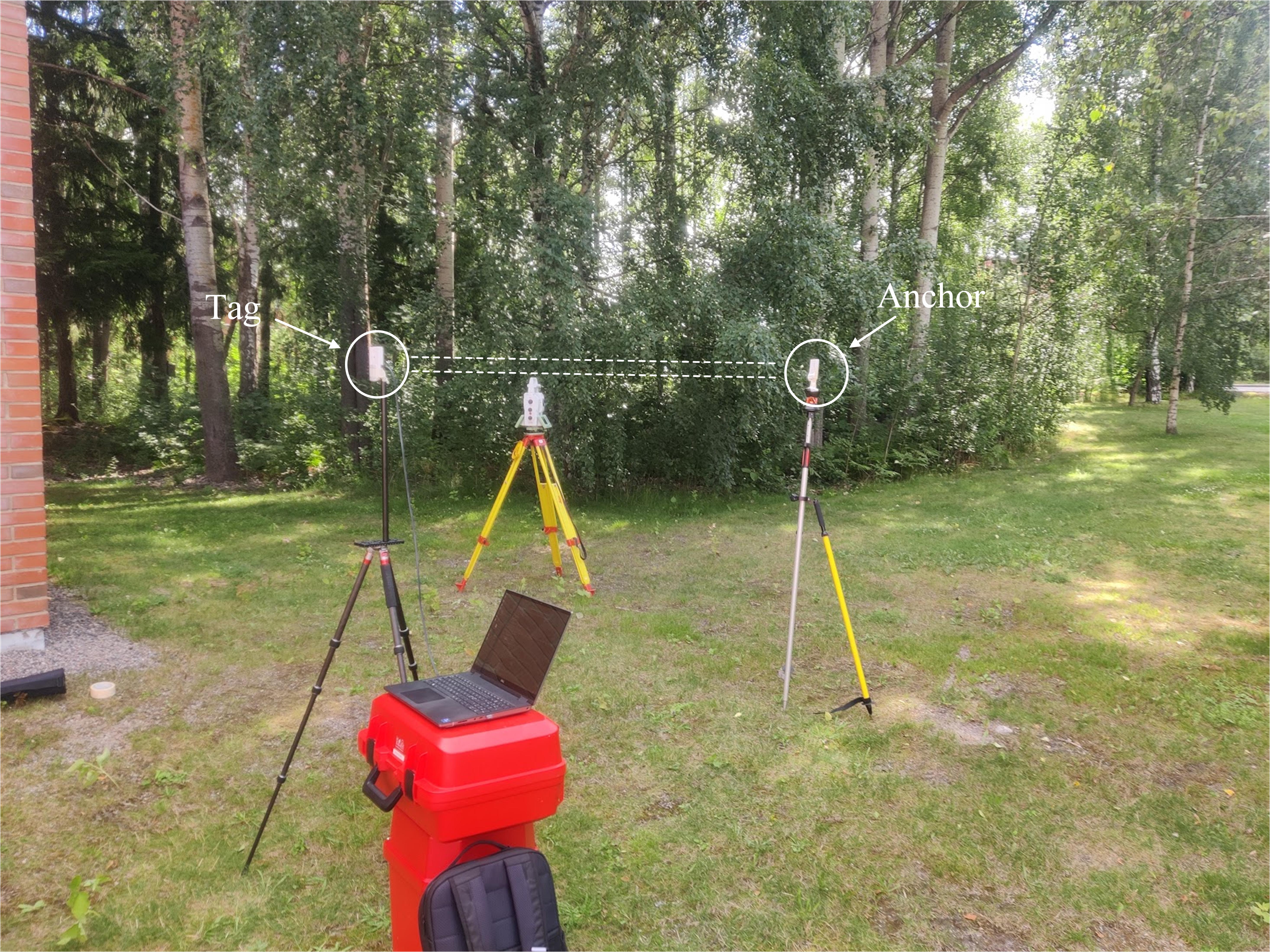}
    \caption{Image taken during referencing of RSS-dependent ranging bias}
    \label{fig:rss-bias-collection}
\end{figure}

We chose to mitigate this bias in order to enable error mitigation also in LoS conditions. Therefore, we referenced the range error in LoS conditions to estimate RSS-dependent bias as function of measured range. In an open grass area, we collected ranges from 120 exchanges at 45 separate locations that spanned distances between 1\,m and 25\,m. The measurement setup is shown in \cref{fig:rss-bias-collection}: we mounted the tag to a tripod at head height (on the left) and the anchor to the total station prism on a separate tripod (on the right), and used the Leica TS60 total station (in the back) to supply ranging ground-truth. With the collected data, we fitted a second-degree polynomial function to estimate RSS-dependent bias in LoS based on measured range. We chose the polynomial to depend on the log-measured range, in order better enforce an increasing function. 
That is, we estimated bias as 
\begin{equation}
  \hat{b}(\hat{d}) = c_0 + c_1 \ln \hat{d} + c_2 \left(\ln \hat{d}\right)^{2},
  \label{eq:bias_model}
\end{equation}
where the coefficients $c_0,c_1, c_2$ were fitted in the least-squares sense to the referenced range errors $\hat{d} - d$. Bias-corrected ranges were then obtained as $\tilde{d} = \hat{d} - \hat{b}(\hat{d})$.

\begin{figure}[tbh]
    \centering
    \includegraphics[width=0.85\linewidth, trim = {7mm, 4mm, 20mm, 18mm}, clip]{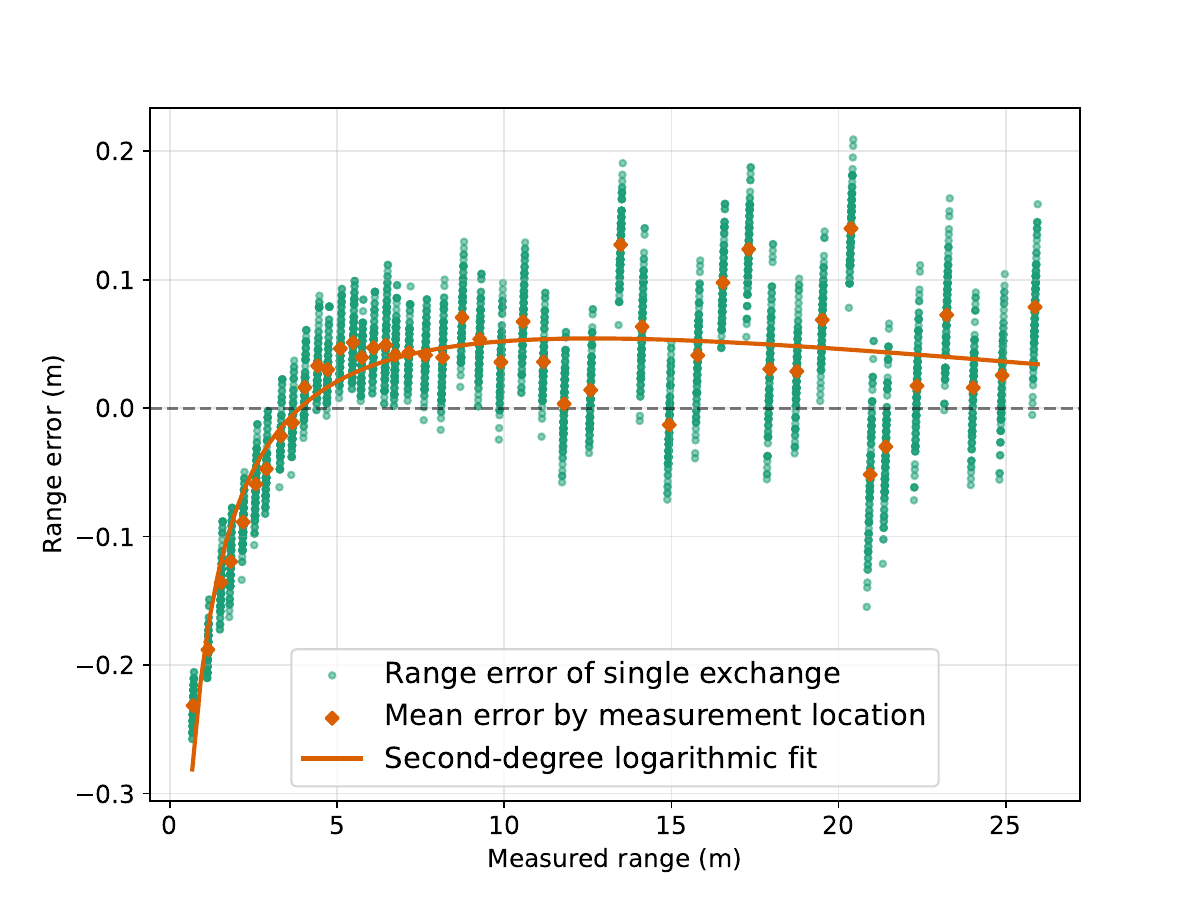}
    \caption{Range error as function of measured range by both the collected ranging data and the fitted estimator. In addition, the mean error is given for each measurement location.}
    \label{fig:rss-bias-res}
\end{figure}

\Cref{fig:rss-bias-res} shows the collected ranging data and resulting polynomial used to estimate RSS-dependent ranging bias. We attribute the oscillations in bias to ground-reflected multipaths, and note that the fitted estimator aligns quite well to the data at short ranges, but less so for longer ranges. On the full ranging dataset (\cref{sec:ranging-ds}), the fitted estimator reduced ranging RMSE in LoS from a 6.4\,cm baseline to 5.8\,cm after correction. In terms of consistency, the estimator reduced absolute error in 50\% of these LoS cases. 

\subsection{Ranging Dataset} \label{sec:ranging-ds}
We collected the ranging dataset from both portions of test site 1, introduced in \cref{sec:test-site}. We performed 60 ranging exchanges at each of 78 separate measurement locations in differing ranging conditions; LoS (38 locations), weak LoS (16 locs.), and NLoS (24 locs.). LoS conditions implied at most minor obstructions (leafy branches), weak LoS implied spruce branches or borderline obstructing tree stems, and NLoS implied a heavily obstructing stem often close to either UWB device. The Leica TS60 total station supplied positioning ground truth for all devices and locations. Consequently, ranging exchanges were supplied with both LoS- and range error labels. 

Data collection practices were similar to those in \cref{sec:rss-bias}: the tag was mounted to a tree (horizontally offset roughly 0.5\,m from the stem) and the anchor to the total station prism on a tripod. All devices were mounted at roughly head height. 

\begin{figure*}[tbh]
    \centering
    \begin{subfigure}[b]{0.48\textwidth}
        \centering
        \includegraphics[width=0.99\linewidth, trim = {3mm, 1.5mm, 19mm, 18mm}, clip]{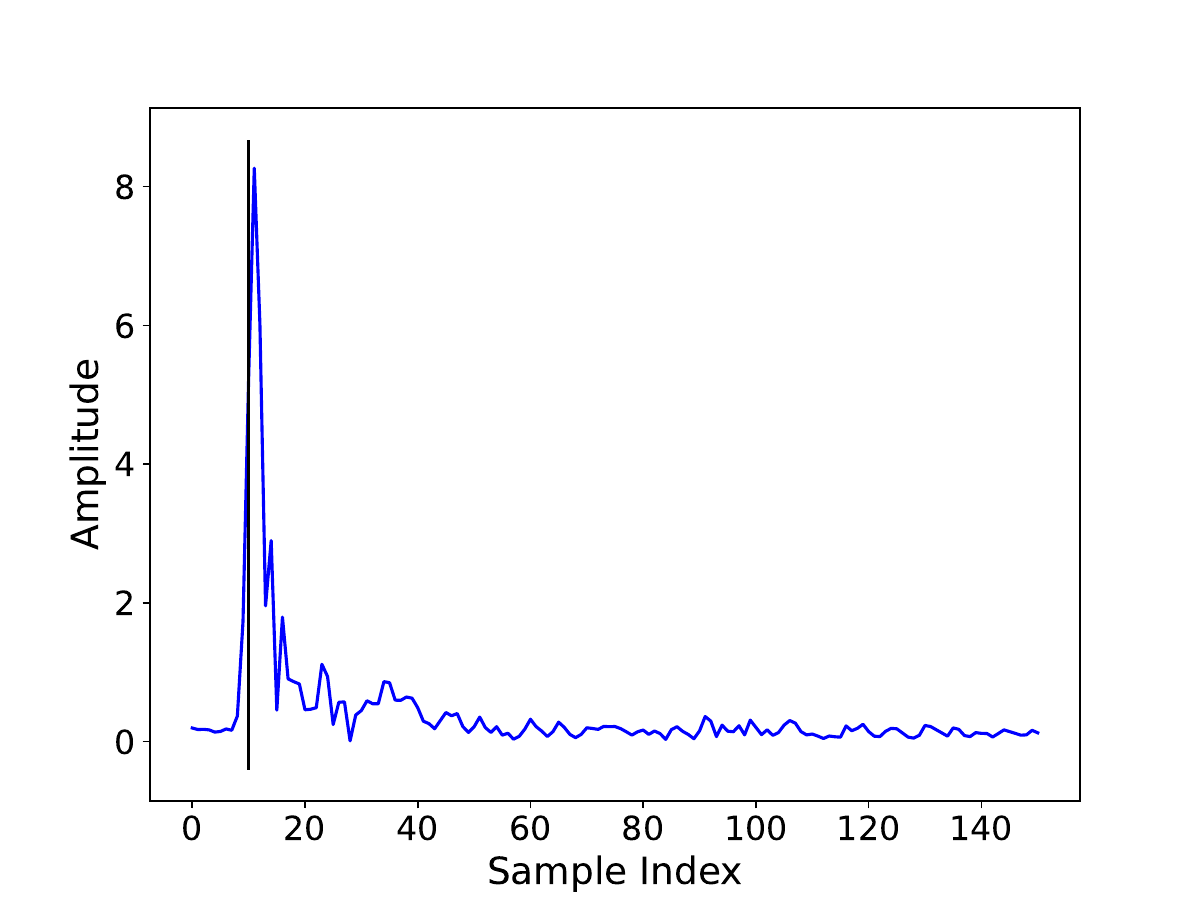}
        \caption{}
        \label{fig:cir-ex-los}
    \end{subfigure}
    \hfill
    \begin{subfigure}[b]{0.48\textwidth}
        \centering
        \includegraphics[width=0.99\linewidth, trim = {3mm, 1.5mm, 19mm, 18mm}, clip]{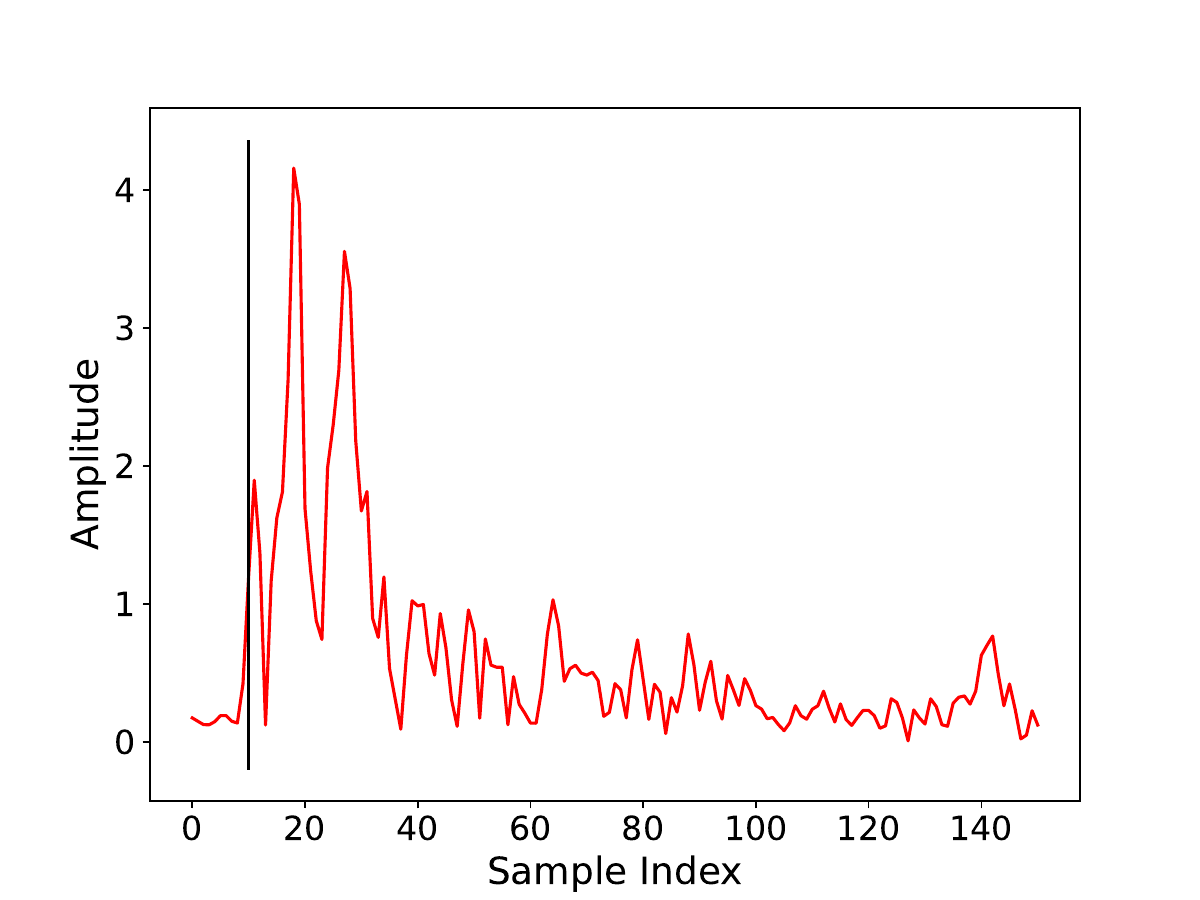}
        \caption{}
        \label{fig:cir-ex-nlos}
    \end{subfigure}
    \caption{Examples of CIR amplitudes in (\textbf{a}) LoS and (\textbf{b}) NLoS conditions. The black vertical lines indicate the first path index position.}
\end{figure*}

We preprocessed ranging data by outlier filtering, and correcting RSS-dependent ranging bias. We firstly filtered out exchanges showing data loss at transmission, and then removed exchanges whose ranges differed from the median range by more than 2.5 standard deviations among exchanges at the same measurement location (as is done in \citet{gallacher23insight,ember24rela}). 
Let $D_l$ denote ranges measured at location $l$, and $\sigma_l$ and $\operatorname{med}(D_l)$ the standard deviation and median of $D_l$. A range $\hat{d} \in D_l$ was retained only if 
\begin{equation}
    \vert \hat{d} - \operatorname{med}(D_l)\vert < 2.5 \sigma_l. \label{eq:outlier}
\end{equation}
We corrected RSS-dependent bias from ranges by subtracting the error estimated with the fitted estimator described in \cref{sec:rss-bias}. The full preprocessed dataset contained 4590 ranging exchanges. \cref{fig:cir-ex-los,fig:cir-ex-nlos} visualize CIR amplitudes from the ranging dataset in both LoS and NLoS conditions. \cref{fig:cir-ex-nlos} shows strong attenuation on the first path. 


A fifth of the dataset was held out as test set for final evaluation, and the rest was used for model training. We sampled the held-out portion randomly based on measurement location in a stratified manner, implying that the portions contained separate measurement locations and had similar LoS-label distributions.

\subsection{Model Training} \label{sec:model-training}
In terms of models, we chose XGBoost\footnote{Library link: \url{https://xgboost.readthedocs.io/en/release_3.2.0/}} \citep{chen2016xgboost} 
models and the deep learning model REMnet \citep{angarano2021robust} for both tasks. We modified REMnet for classification by adding the sigmoid activation after the final dense layer. We implemented and trained REMnet models in PyTorch\footnote{Library link: \url{https://docs.pytorch.org/docs/2.11/}} \citep{pytorch_ref}. 

We chose these models because they are adaptable to complex patterns, and configurable in terms of size and complexity. Furthermore, both have been investigated in a resource-constrained setting \citep{angarano2022ultra,gallacher23insight,gallacher2022poster}. XGBoost can potentially compute predictions very fast due to minimal input processing, and REMnet can be trained to extract powerful high-level features. 

A supervised approach was taken in training: NLoS classifiers output a binary class label; LoS or NLoS, and range error estimators were trained as regression models. We used only LoS and NLoS classes for training classifiers, as we assessed the weak LoS class to poorly fit into the binary division (similarly to \citet{stocker2021performance}). However, we trained regressors on all data to avoid condition-specific models dependent on detection performance. 

We trained XGBoost NLoS classifiers and range error estimators with weight decay set to $\lambda = 1000$, and other parameters set to default values (exempting those mentioned in \cref{sec:hyperparam}) using binary cross-entropy and mean-squared error loss, respectively. We used early stopping on a validation set, with a 10-iteration patience, to regularize training. 

We configured REMnet models with drop-out probability $0.4$, and reduction ratio $r = 2$. We chose a small reduction ratio due to examined channel counts being small.   
We used stochastic gradients descent to train REMnet models, a batch size of 8, the \texttt{Adam} optimizer, whose weight decay was set to $0.03$ in range error estimation and $0.01$ in classification and other parameters to default values. We scheduled learning rate using the \texttt{OneCycleLR} scheduler over a maximum of 70 epochs, with default parameters apart from \texttt{div\_factor} and maximum learning rate set to $5.0$ and $\qty{3e-4}{}$. 
A small batch size was chosen to promote generalization, and heavy weight decay counteracted the absence of normalization layers (regularization) in the network, and learning rate scheduling prevented overfitting in the beginning of training. Again, we used early stopping on the validation set with a 20-epoch patience for regularization. We trained NLoS classifiers and range error estimators to minimize binary cross-entropy and Huber (with threshold $\delta_H = 1.0\,\text{m}$) loss, respectively. For a training exchange with CIR window $\textbf{h}$, NLoS label $y \in \{0, 1\}$, and range error $\Delta d$, these losses are given as
\begin{equation}
  \mathcal{L}_{\mathrm{BCE}} = -\, y \ln g(\textbf{h}) - (1 - y) \ln\bigl(1 - g(\textbf{h})\bigr),
  \label{eq:bce}
\end{equation}
\begin{equation}
  \mathcal{L}_{\mathrm{H}}(e) =
  \begin{cases}
    \tfrac{1}{2} e^{2}, & |e| < \delta_{\mathrm{H}},\\[2pt]
    \delta_{\mathrm{H}} \bigl(|e| - \tfrac{1}{2}\delta_{\mathrm{H}}\bigr), & |e| \geq \delta_{\mathrm{H}},
  \end{cases}
  \label{eq:huber}
\end{equation}
where $g(\textbf{h}) \in [0, 1]$ is the classifier output and $e = \Delta\hat{d}(\textbf{h}) - \Delta d$ is the error of the estimated range error.

\subsubsection{Hyperparameter Selection} \label{sec:hyperparam}
Important hyperparameters related to model size (complexity) and CIR window length. We measured the size of XGBoost by maximum depth $d$ and number of estimators (trees) $n$, and the size of REMnet by the number of channels $F$ and residual reduction modules $N$ in the architecture. We parametrized CIR window length by sample count before and after the FP index, denoted as $n_1$ and $n_2$. Both models take as input the CIR amplitude window around the first-path index $\tau_{\mathrm{FP}}$,
\begin{equation}
  \mathbf{h} = \left(\, h[\tau_{\mathrm{FP}} - n_1],\;
  \dots,\; h[\tau_{\mathrm{FP}} + n_2 - 1] \,\right)^{\intercal}
  \in \mathbb{R}^{n_1 + n_2},
  \label{eq:cir_window}
\end{equation}
where $h$ denotes a vector of all (in this case, 992) ordered CIR amplitudes.
\Cref{tab:hyperparam} presents explored hyperparameter values.

\begin{table}[!tbh]
    \centering
    \caption{Explored hyperparameters and their values.}
    \label{tab:hyperparam}
    \setlength{\tabcolsep}{8pt}
    \renewcommand{\arraystretch}{1.25}
    \small
    \begin{tabular}{cc} \hline
        Parameter & Explored values \\ \hline
        $d$ &  $\{1, 2, 3, 6, 10\}$   \\
        $n$ &  $\{5, 10, 20, 40, 80, 100\}$ \\
        $F$ &  $\{4, 8, 16\}$ \\ 
        $N$ &  $\{1, 2, 3, 4, 5\}$  \\
        $n_1$ & $\{5, 10, 15, 20\}$ \\
        $n_2$ & $\{25, 50, 75, 100, 125, 150\}$ \\ \hline
    \end{tabular}
\end{table}

Hyperparameters were chosen in two stages: firstly, with the CIR window length fixed to $n_1 = 20$ and $n_2 = 150$, we explored and chose model-size parameters, followed by exploration and selection of $n_1$ and $n_2$. We chose parameter combinations based on performance metrics evaluated using a grid search approach on a test set in 5-fold cross-validation, where we divided the data into training, and test splits based on measurement location. Similarly, 10\% of each training split was used as a validation set for early stopping. In training NLoS classifiers, splitting was stratified based on LoS-labels to obtain balanced splits.

For NLoS classification, we used accuracy as the primary performance metric, and false positive rate and model parameter count as secondary metrics to resolve ties or minute primary differences.  For range error estimation, we used RMSE (\cref{eq:rmse-range}) and $R^2$-score (\cref{eq:r2}) as primary metrics, and model parameter count as secondary metric. We regarded smaller parameter count as better. In the first stage of hyperparameter selection, we monitored the overfitting gap, measured in terms of either accuracy or RMSE, and chose parameter combinations from the boundary between under- and overfitting models in each decision.

\begin{figure}[tbh]
    \centering
    \includegraphics[width=0.7\linewidth, trim = {8mm, 2mm, 20mm, 15mm}, clip]{
    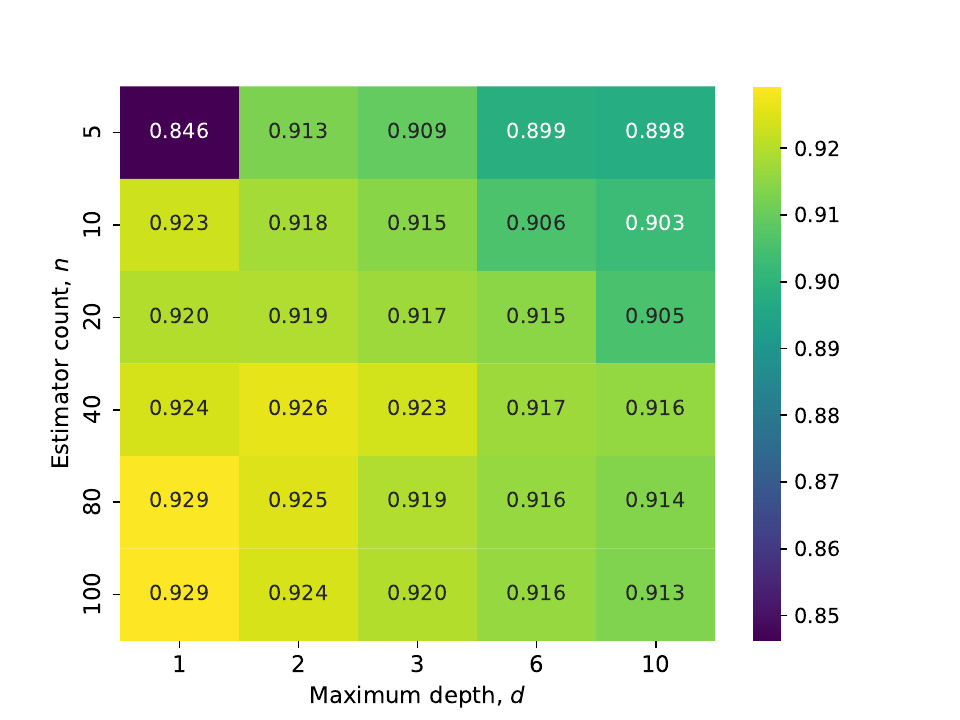}
    \caption{Accuracy results from exploring XGBoost-related parameters in NLoS classification.}
    \label{fig:hyperparam-xgb-acc}
\end{figure}

For instance, \cref{fig:hyperparam-xgb-acc} presents accuracy results from exploring XGBoost-related parameters. Although the results vary relatively little, they favor large ensembles with shallow estimators. This was also reflected in the overfitting metrics, as models with $d = 1$ overfit the least in this sense. 

\Cref{tab:hyperparam-res} presents the results of hyperparameter exploration and selection. Overall, all models had modest amounts of learnable parameters, as the chosen models were neither particularly deep ($d,N$) nor wide ($n,F$). 

\begin{table}[tbh]
    \centering
    \caption{Chosen hyperparameters}
    \label{tab:hyperparam-res}
    \setlength{\tabcolsep}{7pt}
    \renewcommand{\arraystretch}{1.25}
    \footnotesize
    \begin{tabular}{|c|c|c c c c c c|} \hline
         \multirow{2}{*}{Model} & \multirow{2}{*}{Task} & \multicolumn{6}{c|}{Hyperparameters} \\ \cline{3-8}
          & & $n_1$ & $n_2$ & $d$ & $n$ &  $F$ & $N$\\ \hline \hline
          \multirow{2}{*}{XGBoost} & Classification & 5 & 25 & 1 & 80 & -- & -- \\
           & Regression & 5 & 125 & 2 & 20 & -- & -- \\ \hline \hline
           \multirow{2}{*}{REMnet} & Classification & 20 & 125 & -- & -- & 4 & 3 \\
           & Regression & 5 & 125 & -- & -- & 4 & 2 \\ \hline
    \end{tabular}
\end{table}

\subsubsection{Final Training}
With the chosen hyperparameters, we trained the models on all of the training data. To reproduce the effect of early stopping on a validation set, we measured the necessary \textit{extent of training} with early stopping using 10-fold cross-validation, where the folds were split based on measurement location. For XGBoost and REMnet, we measured extent of training as number of estimators ($n$) and gradient steps (parameter update count during training), respectively, once early stopping triggered. In the final training step, we used the median of these cross-validated measures of extent (rounded to the next integer) to trigger end of training.

Consequently, the final XGBoost range error estimator and NLoS classifier contained 17 and 80 estimators. The corresponding gradient step counts for the final REMnet models were 2060 and 5131.

\subsubsection{Post-Training Quantization}
We converted trained REMnet models to TensorFlow Lite models and performed integer quantization, with model parameters converted to 8-bit integers. Integer quantization refers to representing floating-point quantities $r$ as integers $q$, assuming known scale $S$ and zero-point $Z$: $r= S(q-Z)$ \citep{jacob2018quantization}. We used training data as a representative sample in quantization. In this way, the quantized models approximated the original model in fixed-point integer arithmetic.

\subsection{Positioning} \label{sec:PL-Positioning}
In the static positioning application, we positioned the UWB tag through multilateration. 
Based on ranges to each of the four anchors, initial tag positions were computed using least-squares multilateration (as presented and derived by \citet{bregar2018improving}), and subsequently refined with the Gauss-Newton algorithm until the position iterate $p^j$ satisfied $\lVert p^{j} - p^{j+1}\rVert< \qty{1}{\milli\metre}$. That is, the initial tag position was found as $p = \begin{pmatrix} p_x & p_y \end{pmatrix}$ in 
\begin{equation}
    \begin{pmatrix} p_x & p_y & p_x^2 + p_y^2 \end{pmatrix}^\intercal = (A^\intercal A)^{-1} A^\intercal b, 
\end{equation}
where $A$ and $b$ are determined by anchor coordinates and measured ranges. The estimate $p$ was then refined to minimize 
\begin{equation} \textstyle
    \sum_{i=1}^N (r_i - \lVert p - p_i\rVert)^2,
\end{equation}
where $r_i$ and $p_i$ denote the range to and the position of the $i$\textsuperscript{th} anchor. 

In the dynamic setting, we estimated the tag trajectory using a particle filter (i.e.\@, sequential importance resampling \citep{bayesian-filt-smooth}) algorithm outlined in Algorithm \ref{alg:pf} and a constant velocity dynamic model, where the tag state tracked planimetric position and velocity. The particle filter, as opposed to e.g.\@ the simpler extended Kalman filter, was used to easily enable using a Gaussian-mixture measurement model. 

\begin{algorithm}[tbh]
\DontPrintSemicolon
\caption{Particle Filter Update} \label{alg:pf}
\KwIn{particles $X_k=\{(x_k^{(i)}, w_k^{(i)})\}_{i=1}^{1000}$, range $\hat{d}$ to known anchor, and time step $\Delta t = t_{k+1} - t_k$}
\KwOut{updated particles $X_{k+1}$ and tag state $x_{k+1}$}
advance particle dynamics by $\Delta t$\;
add noise to particles (time step $\Delta t$)\nllabel{pf-noising:1} to obtain $\{x_{k+1}^{(i)}\}_{i=1}^{1000}$\;
compute measurement likelihoods $\{p(\hat{d}\, \vert\, x_{k+1}^{(i)}) \}_{i=1}^{1000}$ \;
update particle weights to obtain $\{w_{k+1}^{(i)}\}_{i=1}^{1000}$ \;
\KwRet{$x_{k+1} = \sum_{i=1}^{1000} w_{k+1}^{(i)} x_{k+1}^{(i)}$}\;
\If{$N_{\mathrm{eff}} < 500$}{ 
resample particles with replacement\;
add noise to particles (time step $\frac{\Delta t}{3}$)\; \nllabel{pf-noising:2}
set uniform particle weights\;}
\end{algorithm}

The tag state $x_k = (p_x, p_y, v_x, v_y)^{\intercal}$ evolved according to the constant velocity model
\begin{equation}
  x_{k+1} =
  \begin{bmatrix} I_2 & \Delta t\, I_2 \\ 0 & I_2 \end{bmatrix} x_k
  + \begin{bmatrix} \tfrac{1}{2}\Delta t^{2}\, I_2 \\ \Delta t\, I_2 \end{bmatrix} a_k,
\end{equation}
where $I_2$ denotes the 2-by-2 identity matrix and the first and second terms correspond to lines 1 and 2 of Algorithm \ref{alg:pf}, respectively. Tag dynamics involved acceleration-type noise 
\begin{equation}
  a_k \sim \mathcal{N}\!\left(0, \operatorname{diag}(\sigma_{w_x}^{2}, \sigma_{w_y}^{2})\right),
  \label{eq:cv_model}
\end{equation}
adapted from \citet{baisa2020derivation}, with standard deviations of $\sigma_{w_x} = \sigma_{w_y} = \qty{1.5}{\metre\per\second\squared}$. Noise was added on lines 2 and 8 of Algorithm \ref{alg:pf}. For a range $\hat{d}$ to anchor $j$, the likelihood of the $i$\textsuperscript{th} particle was $p(\hat{d} \mid x_{k+1}^{(i)}) = p(\delta^{(i)})$, with $\delta^{(i)} = \hat{d} - \lVert p_{k+1}^{(i)} - p_j \rVert$ and $p_{k+1}^{(i)}$ denoting the position of $x_{k+1}^{(i)}$. The weights were then updated as
\begin{equation}
  w_{k+1}^{(i)} \propto w_{k}^{(i)}\, p(\hat{d} \mid x_{k+1}^{(i)})
\end{equation}
before normalization. To inhibit sample degeneracy, the particles $\{(x_k^{(i)}, w_k^{(i)})\}_{i=1}^{N_p}$ were resampled with replacement using particle weights $w_k^{(i)}$ as selection probabilities whenever the effective sample size 
\begin{equation} \textstyle
  N_{\mathrm{eff}}^{-1} = \sum_{i=1}^{N_p} \bigl(w_{k+1}^{(i)}\bigr)^{2}
  \label{eq:pf_update}
\end{equation}
dropped to below $N_p/2$. We used $N_p = 1000$ particles.

Particles were initialized close to the actual starting position, as computed through multilateration using the first four range measurements, and the trajectory was updated after every ranging exchange. Updates employed a measurement likelihood $p(\delta^{(i)})$ in the form of a Gaussian mixture: 
\begin{align}
    p(\delta^{(i)}) &= \varepsilon \mathcal{N}(\delta^{(i)}\, \vert\, 0,\, 7^2 \text{cm}^2) 
    \\ &\quad+ (1-\varepsilon) \mathcal{N}(\delta^{(i)}\, \vert\, 0,\, 21^2 \text{cm}^2),
\end{align}
where $N(\delta\,\vert\, \mu,\, \sigma^2)$ denotes the normal density with mean $\mu$ and variance $\sigma^2$ evaluated at $\delta$. By default, $\varepsilon = 0.95$ was used, but $\varepsilon = 0.5$ was used in predicted NLoS conditions to increase measurement uncertainty. Intuitively, the mixture has different components for LoS ($\varepsilon$) and NLoS (1-$\varepsilon$) conditions. 

Computed trajectories were compared to the surveyed reference based on closest-correspondence-based matching of trajectory timestamps. Aligning the local time frames of trajectories involved searching for a time offset that minimized positional RMSE between the baseline (no range error mitigation) and reference trajectories.

\subsection{Evaluation} \label{sec:mat-meth-evaluation}
We evaluated the trained models both on their respective tasks the held-out portion of the ranging dataset, and together in a positioning context. We also estimated model storage size and memory usage. 

We evaluated NLoS classifier performance in terms of accuracy, precision and recall. We treated NLoS conditions as the positive prediction, and subsequently defined the used metrics as portion of correct predictions among all predictions, portion of true positive predictions among all predictions, and portion of true positive predictions among true positive cases, respectively. 

We evaluated range error estimator performance in terms of RMSE, MAE, and coefficient of determination, i.e.\@ $R^2$-score, defined as
\begin{align} \allowdisplaybreaks
    \text{RMSE} &= \left(\frac{1}{N} \sum_{i=1}^N \lVert f_i - y_i \rVert ^2 \right)^{1/2}, \label{eq:rmse-range} \displaybreak[2] \\
    \text{MAE} &= \frac{1}{N}\sum_{i=1}^N \lVert f_i - y_i \rVert, \label{eq:mae} \\
    R^2 &= 1 - \frac{  \sum_{i=1}^N (f_i - y_i)^2 }{ \sum_{i=1}^N (y_i - \Bar{y})^2 }\text{, and} & &\Bar{y} = \frac{1}{N}\sum_{i=1}^N y_i, \label{eq:r2}
\end{align}
where $f_i$ and $y_i$ denote estimated and true predictions, and $\lVert\cdot\rVert$ the Euclidean norm. 

We performed positioning in the horizontal plane, due to devices having similar heights during data collection, and measured positioning accuracy in terms of RMSE, \cref{eq:rmse-range}, and MAE, \cref{eq:mae}. We also estimated model storage size and peak random access memory usage. For XGBoost models, storage size was estimated as the the complied object file size after converting models to C-code using \texttt{m2cgen}\footnote{Available at \url{https://github.com/BayesWitnesses/m2cgen}}. We used the GNU compiler collection with the \texttt{0s} size optimization. For REMnet models, we estimated storage size as the size of FlatBuffer arrays representing the TensorFlow Lite models. XGBoost memory use could be inferred from its working principles: a single floating-point variable is needed, and we estimated REMnet memory use as the total allocation size obtained with the TensorFlow Lite for Microcontrollers\footnote{Available at \url{https://github.com/tensorflow/tflite-micro}} interpreter.

\subsubsection{Experimental Evaluation} \label{sec:exp-evaluation}
\begin{figure}[tbh]
    \centering
    \includegraphics[width=0.9\linewidth, trim = {2pt, 9pt, 2pt, 2pt}, clip]{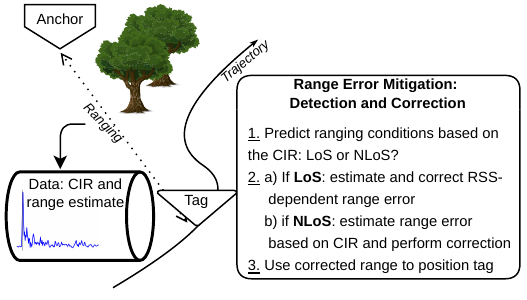}
    \caption{Illustration of range error mitigation}
    \label{fig:flowchart}
\end{figure}

We evaluated the effect of mitigation in static and dynamic positioning applications. Here, we compared performance against that in the baseline base, where uncorrected ranges were used. The developed tools for error mitigation were combined in a \textit{detection and correction} strategy (visualized in \cref{fig:flowchart}). This involved first detecting poor ranging conditions based on the CIR in NLoS classification, followed by correction of either RSS-dependent ranging bias in LoS or range error (predicted from the CIR) in NLoS conditions. 
That is, denoting the NLoS classifier output by $g(\mathbf{h}) \in [0, 1]$ and the range error estimator by $\Delta\hat{d}(\mathbf{h})$, the corrected range was computed as
\begin{equation}
  \begin{cases}
    \hat{d} - \hat{b}(\hat{d}), & g(\mathbf{h}) \leq 0.5 \quad \text{(LoS)},\\[2pt]
    \hat{d} - \Delta\hat{d}(\mathbf{h}), & g(\mathbf{h}) > 0.5 \quad \text{(NLoS)}.
  \end{cases}
  \label{eq:det_corr}
\end{equation}
We paired the two models within XGBoost and REMnet, respectively, to produce two model combinations. 

\begin{figure}[tbh]
    \centering
    \includegraphics[width=0.95\linewidth, trim = {2mm, 2mm, 2mm, 2mm}, clip]{
    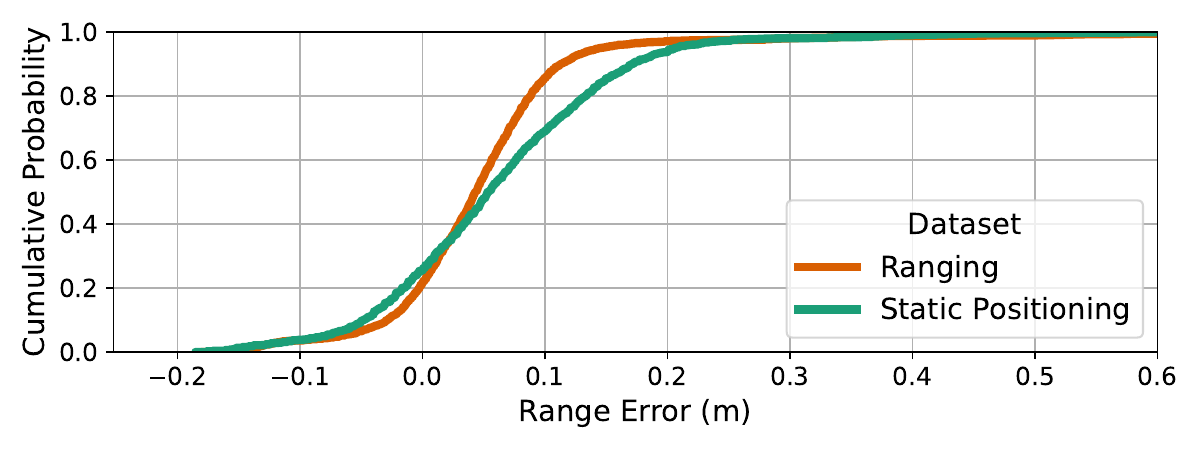}
    \caption{Range error distributions}
    \label{fig:desc-range-error}
\end{figure}

In the static setting, we performed evaluation on a static positioning dataset.
We collected it in the main portion of test site 1 (\cref{sec:test-site}) using four anchors and the tag device mounted to the total station prism. At 16 separate measurement locations, we performed 30 ranging exchanges to each anchor. We placed the tag in varying amounts of obstruction; from all anchors in LoS to several of them being obstructed. We set anchor antenna delays to the same values are the calibrated anchor, and mounted the anchors as described in \cref{sec:ranging-ds} to trees on the corners of the main portion. We measured ground-truth positions for all devices by total station. \Cref{fig:desc-range-error} visualizes range error distributions for the ranging and static positioning datasets. Notably, most range errors are within 20\,cm in absolute value.

In the dynamic setting, evaluation relied on a similar dataset for dynamic positioning collected in test site 2 (\cref{sec:test-site}). 
The data collection process was very similar to that above, with the exception of the tag continuously performing ranging to the four anchors while it was slowly walked across the test site with the total station tracking the prism at an approximate 10\,Hz logging rate. Movement paused (i) when the total station lost track of the prism due to visual occlusion  and (ii) close to certain larger tree stems so as to cause severe NLoS conditions for ranging. The tag was configured to initiate a new round of ranging exchanges to each anchor every 150\,ms (implying an approximate 27\,Hz combined ranging rate) and to timestamp each exchange. 

\subsubsection{Ablation Study} \label{sec:ablation}
To estimate the contributions of parts of the detection and correction pipeline in ranging and positioning, we performed two ablation studies in the static and dynamic experimental evaluations. These corresponded to hybrid error mitigation strategies, namely LoS- and NLoS-error-correction (abbreviated as LoS-EC and NLoS-EC). That is, these involved detecting NLoS conditions, and performing error correction only in either predicted LoS or NLoS conditions, as is given in \cref{eq:det_corr}.

\section{Experimental Results and Analysis} \label{sec:results}
We present the forest test sites and results regarding task-specific model performance and the impact of range error mitigation strategies in positioning, as well as model size and memory usage metrics.  

\subsection{Test Sites} \label{sec:test-site}
\begin{figure}[tbh]
    \centering
    \includegraphics[width=0.6\linewidth]{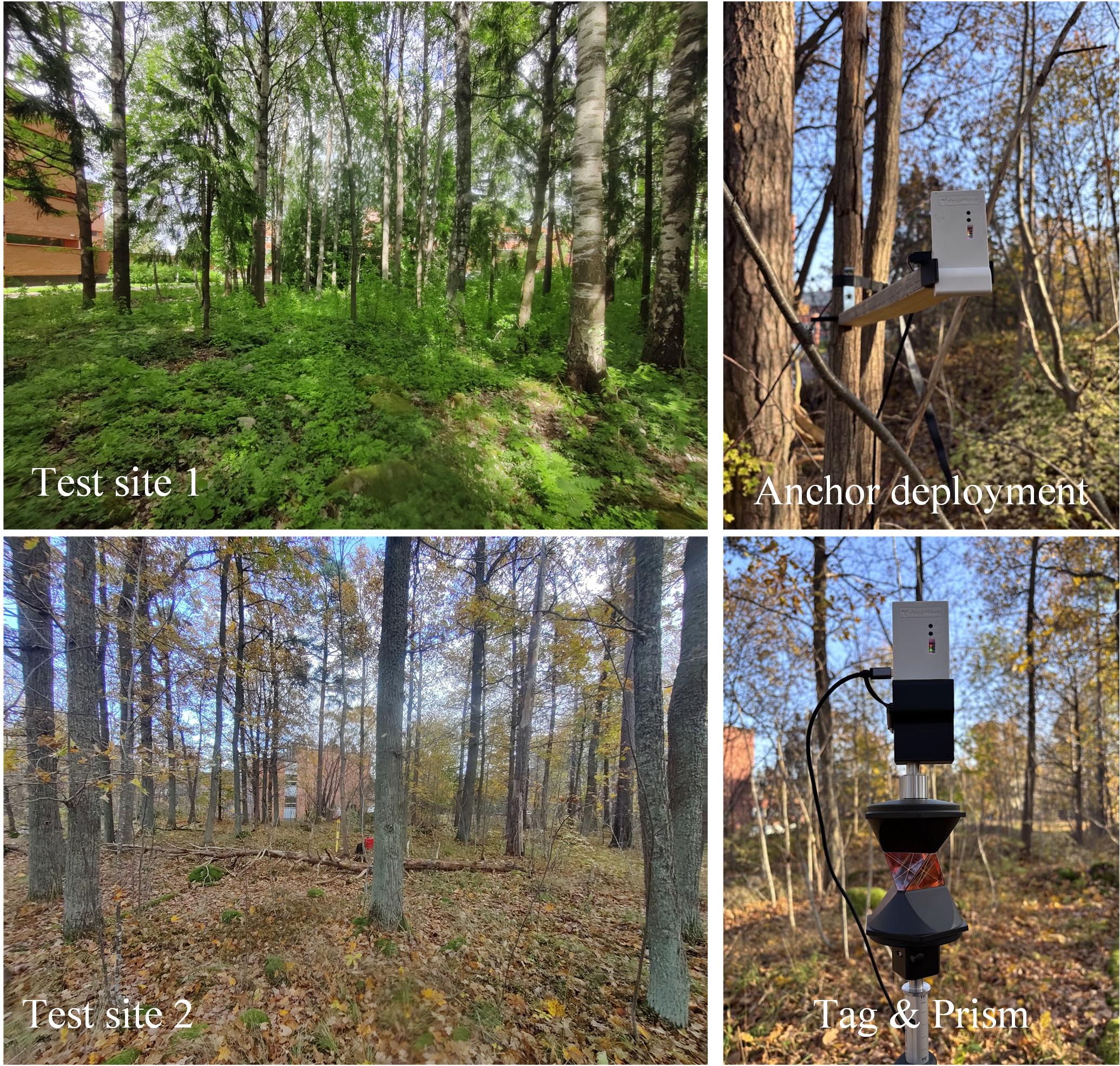}
    \caption{Image depicting the main portion of the test sites. The static and dynamic evaluation data were collected at test sites 1 and 2, respectively. Each UWB anchor was mounted on a tree using a custom-built bracket approximately 0.5 m in length. The UWB tag was mounted together with the prism.}
    \label{fig:test-sites}
\end{figure}

Two test sites, shown in \cref{fig:test-sites} were chosen for testing.  
Test site 1 is a small, approx. $\qty{430}{\metre\squared}$, forest area surrounded by built environment located in Espoo, Finland. Data collection focused on two portions of the test site: (i) a main portion with sparsely distributed deciduous trees (mostly aspen and some common oaks), and sparse understory vegetation, and (ii) a smaller secondary portion containing a group of mature Norway spruce. \cref{fig:test-sites} portrays the main portion (see Test site 1). 
To enable precise visualization in the static testing, we estimated test site tree positions from a point cloud collected using the Faro Orbis mobile laser scanner mounted to a backpack rig. Individual trees were segmented with an in-house version of ForestFormer3D \citep{xiang2025forestformer3d}, and tree positions were estimated as the centroids of convex hulls fitted to the lowest 3 meters of each segment. 

Test site 2 had a separate location in Espoo, Finland and a similar mature stem density to test site 1 and a considerable amount of Norway maple saplings. There, most mature trees were common oaks. The test site is depicted in \cref{fig:test-sites} (see Test site 2). The largest differences to the above site relate to test site vegetation and size. Site 1 had little understory vegetation, while site 2 had plenty saplings and roughly twice the surface area, implying longer tag--anchor distances. No tree positions were available for this site. 

\subsection{Task-Wise Results}
\Cref{tab:cls} presents NLoS classifier performance metrics on the held out test set. The XGBoost classifiers performed reasonably well while the REMnet classifier missed considerably more positive cases, as indicated by lower recall. Overall, both classifiers found adequate separation between the classes but made notable false positive or negative predictions (or both). 

\Cref{tab:reg} presents range error mitigation performance on the held-out test set. Due to the employed range error model, \cref{eq:range-error-model}, ranging RMSE and MAE can be interpreted as describing range error after mitigation. Neither model improved ranging accuracy in LoS, while both models improved error metrics by 35--39\% in NLoS conditions. In weak LoS, both models perform similarly, obtaining slight improvements in error metrics. Overall, both models capture minute portions of range error variance, as described by negative $R^2$-scores. Even in NLoS conditions, poor $R^2$-scores indicate failure to consistently estimate errors. 

\begin{table}[tbh]
    \centering
    \caption{NLoS classification metrics on the held out test set.}
    \label{tab:cls}
    \setlength{\tabcolsep}{8pt}
    \renewcommand{\arraystretch}{1.25}
    \small
    \begin{tabular}{cccc} \hline 
        \multirow{2}{*}{Model} & \multicolumn{3}{c}{Metric}  \\ \cline{2-4}
         & Accuracy & Precision & Recall \\ \hline 
        XGBoost & 0.89 & 0.75 & 0.98 \\
        REMnet  & 0.82 & 0.74 & 0.72 \\ \hline
    \end{tabular}
\end{table}

\begin{table}[tbh]
    \centering
    \caption{Range error estimation metrics on the held out test sets, together with metrics for baseline error. RMSE and MAE are given in cm; $R^2$ is unitless.}
    \label{tab:reg}
    \setlength{\tabcolsep}{7pt}
    \renewcommand{\arraystretch}{1.25}
    \small
    \begin{tabular}{|c c|c c c c|} \hline
    \multirow{2}{*}{Model} & \multirow{2}{*}{Metric} & \multicolumn{4}{c|} {Condition(s)} \\ \cline{3-6}
     &                                               & LoS & Weak LoS & NLoS & All \\ \hline \hline
    \multirow{2}{*}{\textit{No Model}} & RMSE & 4.09 & 12.06 & 7.55 & 7.68 \\
     & MAE & 3.41 & 10.68 & 6.35 & 5.96 \\    \hline \hline 
    \multirow{3}{*}{XGBoost}&RMSE& 5.8 & 10.9 & \textbf{4.9} & 7.2 \\ 
                       & MAE     & 4.7 & 8.8 & \textbf{3.9} & 5.6 \\ 
                         & $R^2$ & -1.21 & -0.54 & -0.09 & -0.04 \\ \hline \hline
    \multirow{3}{*}{REMnet}&RMSE & 7.6 & 11.5 & \textbf{4.8} & 8.2 \\
                 &           MAE & 6.4 & 9.5 & \textbf{3.9} & 6.5 \\
                 &         $R^2$ & -2.89 & -0.71 & -0.06 & -0.15 \\ \hline
    \end{tabular}
\end{table}

\FloatBarrier
\subsection{Experimental Results}
\begin{figure}[!htb]
    \centering
    \includegraphics[width=0.7\linewidth, trim = {0.5mm, 2.5mm, 1mm, 2.5mm}, clip]{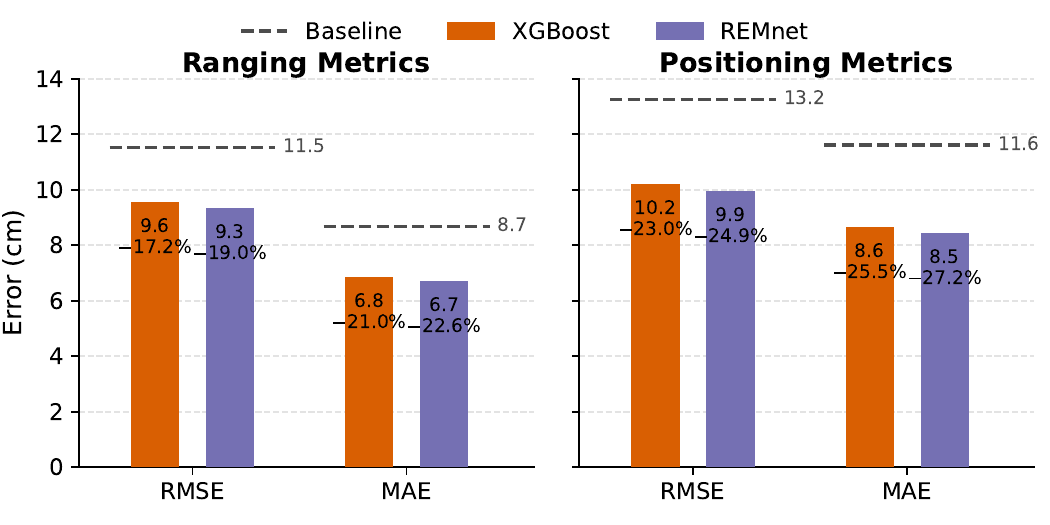}
    \caption{Ranging and positioning metrics from the static setting. Baseline metrics are given with dashed lines, and bars are annotated with their values and relative differences compared to the baseline.}
    \label{fig:stat-pos-results}
\end{figure}

\Cref{fig:stat-pos-results} presents ranging and positioning metrics from the static positioning evaluation. Both models improved ranging and positioning accuracy, with the REMnet-based model performing slightly better in all cases. Models yielded slightly better improvements in positioning than ranging, partly due to interaction effects, as each position depends on several ranges.

\begin{figure}[!htb]
    \centering
    \includegraphics[width=0.7\linewidth, trim = {1.5mm, 1.5mm, 2mm, 2mm}, clip]{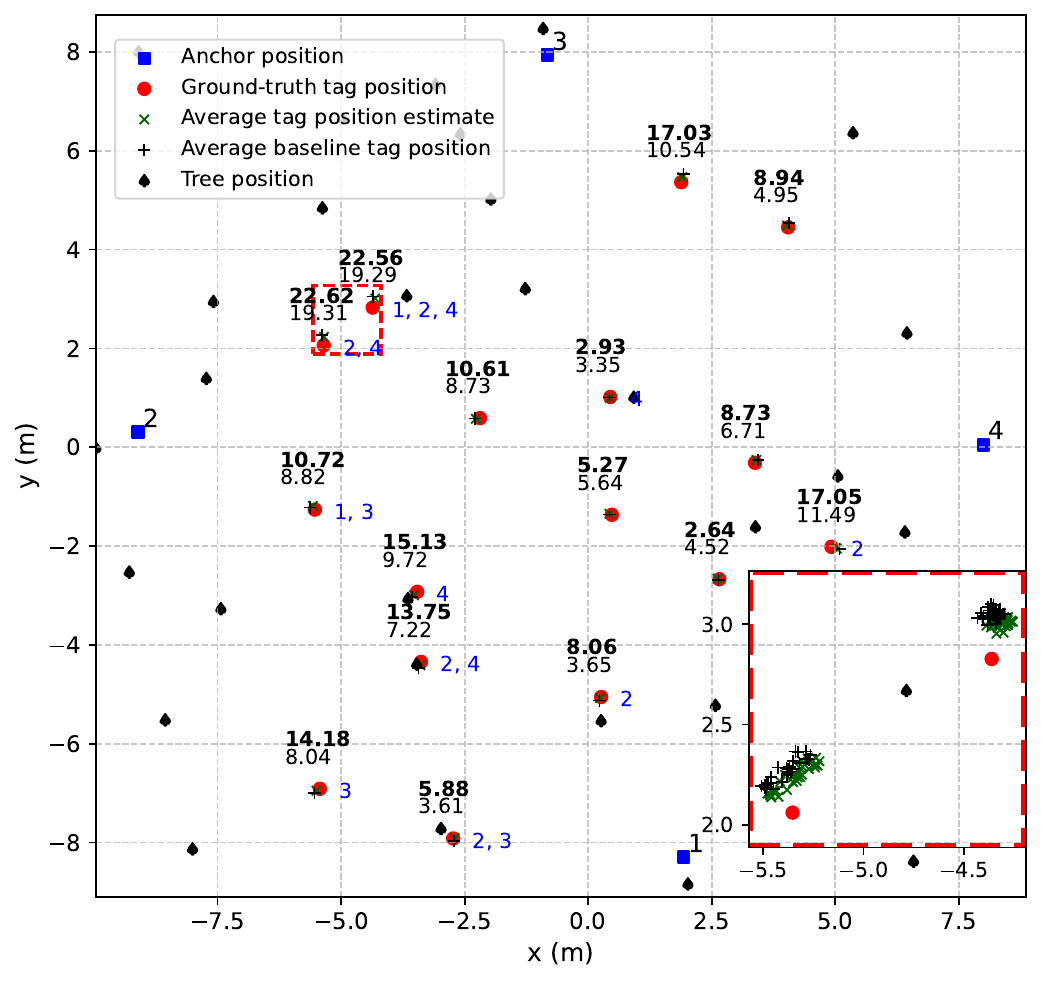}
    \caption{Figure showing ground-truth tag and anchor positions, averages of positions without (baseline) and with error mitigation, as well as tree positions. Anchors are annotated with device identifiers, and each tag position is annotated with positioning MAE before (bolded, in cm) and after error mitigation as well as identifiers to anchors detected as in NLoS in at least one exchange (in blue). The inset (outlined in red) shows raw position estimates, not averages.}
    \label{fig:pos-eval}
\end{figure}

\Cref{fig:pos-eval} presents mitigation performance of the REMnet combination for each measurement location. Tree positions were aligned to the total station coordinate frame by least-squares registration of mounting points, i.e.\@ trees, and anchor positions for anchors 1 and 3. That is, the alignment is slightly imprecise. In several locations, mitigation performed as expected, indicated by justified NLoS detections and decreases in MAE. However, mitigation also reduced accuracy in some locations.

Here, the inset shows raw position estimates from two locations with the worst baseline errors. Unfortunately, mitigation failed to substantially improve ranging accuracy to anchors 1, 2, and 4, resulting in minor improvements to positioning. NLoS detections and the error directions here suggest that both anchors 2 and 4 were severely obstructed, contributing to high baseline error.

\begin{figure}[tbh]
    \centering
    \includegraphics[width=0.65\linewidth, trim = {2mm, 2mm, 4mm, 4mm}, clip]{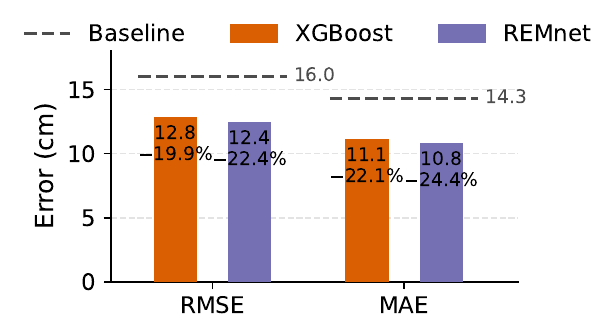}
    \caption{Positioning metrics from the dynamic positioning evaluation. Annotations are similar to those in \cref{fig:stat-pos-results}.}
    \label{fig:dyn-pos-results}
\end{figure}

\Cref{fig:dyn-pos-results} visualizes positioning error metrics from the dynamic positioning evaluation. Overall, the results are similar to those in the static setting (\cref{fig:stat-pos-results}), apart from slightly higher error scales and slightly lower relative improvements compared to the baseline.

\begin{figure}[tbh]
    \centering
    \includegraphics[width=0.9\linewidth, trim = {2mm, 2mm, 2mm, 2mm}, clip]{
    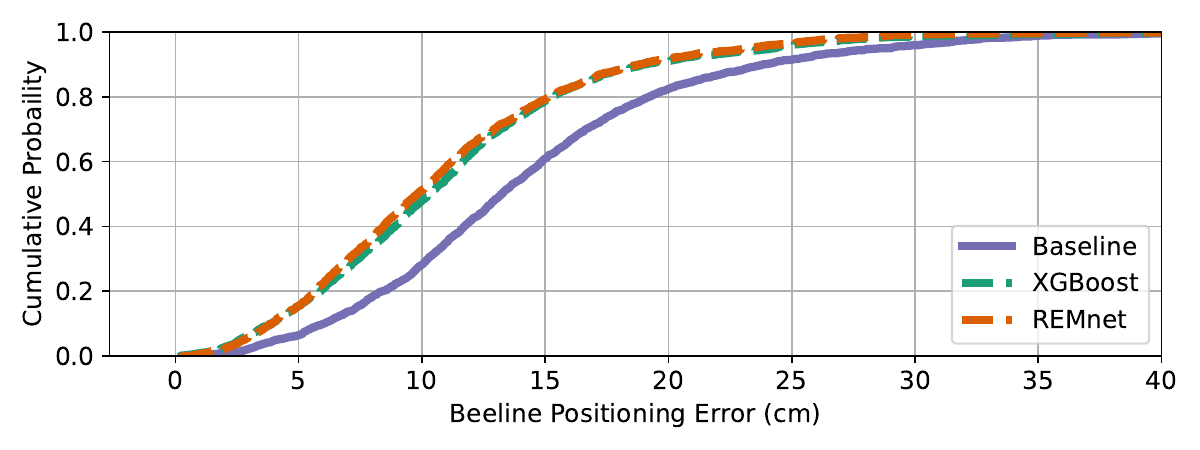}
    \caption{Cumulative distributions of positioning errors in the dynamic positioning evaluation}
    \label{fig:dyn-cdf}
\end{figure}

\Cref{fig:dyn-cdf} shows the cumulative distributions of positioning errors in the dynamic setting. Both models perform similarly, decreasing error quantiles by up to 5\,cm. 

\begin{figure}[tbh]
    \centering
    \includegraphics[width=0.7\linewidth, trim = {18mm, 10mm, 30mm, 23mm}, clip]{
    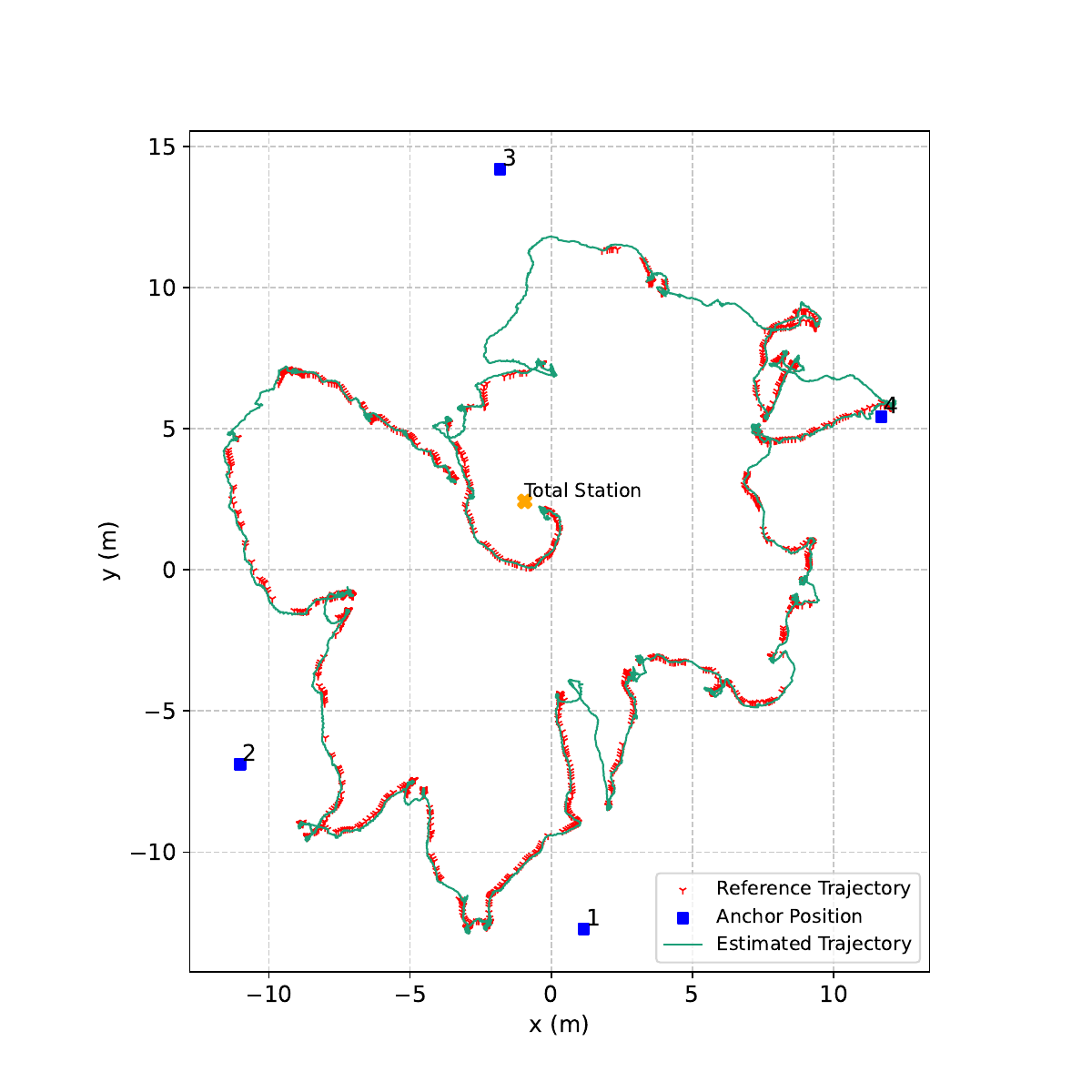}
    \caption{Trajectory visualization showing the estimated and reference tag trajectories and anchor labels and positions. The tag moved counter-clockwise.}
    \label{fig:traj}
\end{figure}

\Cref{fig:traj} visualizes the estimated trajectory, when the REMnet-based model was used for error correction. Visually, the correspondence to the reference was quite accurate overall. Still, some relatively straight trajectory portions still show persistent discrepancy to the reference. In addition, the trajectory makes a sudden sideways leap near anchor 4 due severe range error. Stationary periods near large tree stems can be seen as clusters of overlapping points, for instance close to anchors 1 and 2.

\begin{figure}[tbh] 
    \centering
    \begin{subfigure}[b]{\textwidth}
        \centering
        \includegraphics[width=\linewidth, trim = {7mm, 7mm, 1mm, 3mm}, clip]{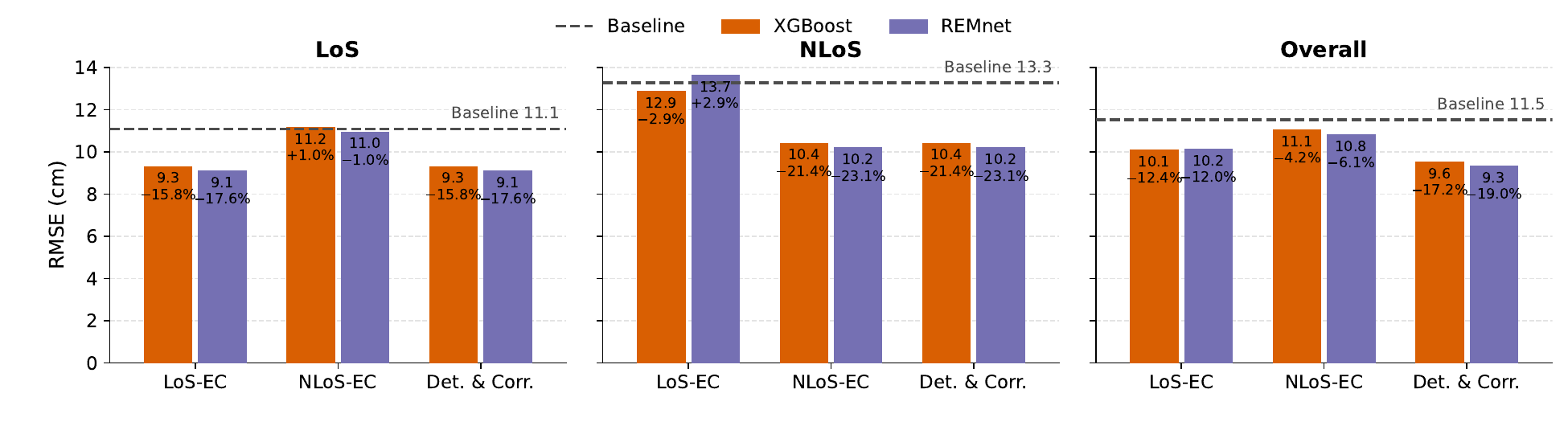}
        \caption{Ranging RMSE metrics in the static positioning evaluation}
        \label{fig:stat-ablation}
    \end{subfigure}%
    
    \begin{subfigure}[b]{\textwidth}
        \centering
        \includegraphics[width=\linewidth, trim = {6mm, 7mm, 1mm, 3mm}, clip]{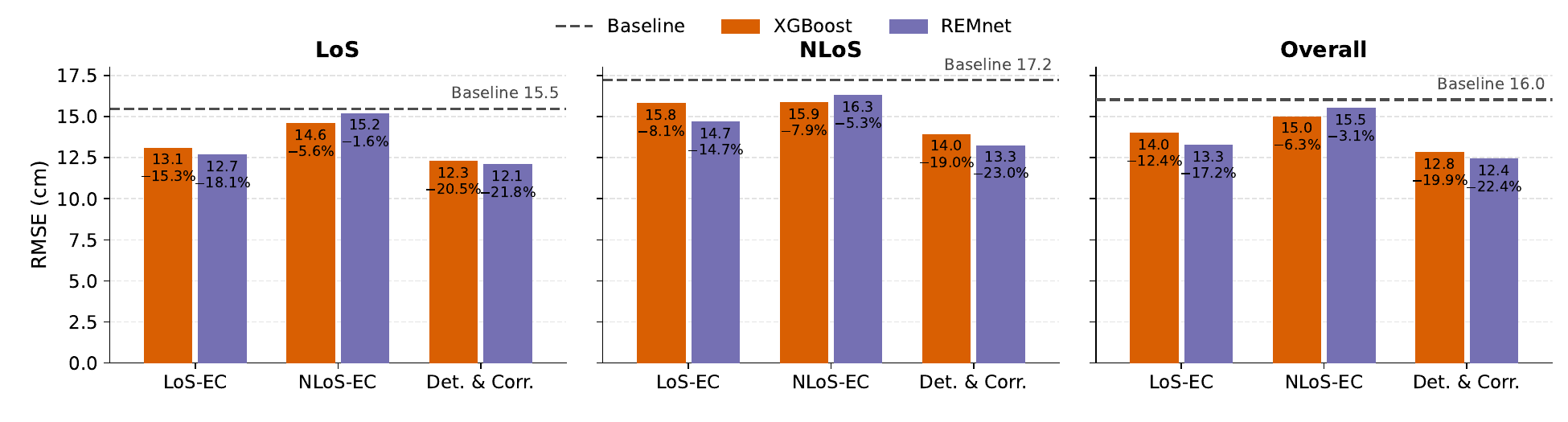}
        \caption{Positioning RMSE metrics in the dynamic positioning evaluation}
        \label{fig:dyn-ablation}
    \end{subfigure}
    \caption{Ablation results: RMSE metrics per \textbf{predicted} conditions and correction mode. Baseline metrics were averaged over NLoS classifiers.}
    \label{fig:main}
\end{figure}

\Cref{fig:stat-ablation} visualizes the contributions of LoS- and NLoS-error-correction to ranging accuracy (in the RMSE-sense) in the static positioning evaluation. Notably, NLoS-EC yielded greater improvements in NLoS than what LoS-EC yielded in LoS conditions. Conversely, LoS-EC clearly contributed more to the overall improvement of detection and correction mode than NLoS-EC. This should be interpreted in the context of roughly 81\% of exchanges being predicted as in LoS conditions (regardless of which classifier was used). Ultimately, correcting errors in both conditions yielded best results here. 

Similarly, \cref{fig:dyn-ablation} visualizes contributions to positioning accuracy in the dynamic positioning evaluation. LoS-EC improved accuracy in all cases more than NLoS-EC that in turn contributed to roughly 14\% (REMnet) or 32\% (XGBoost) of total improvement. Still, models in detection and correction mode performed notably better in all cases than those only performing LoS-EC, meaning that including NLoS-EC yielded worthwhile improvements. These observations should be interpreted in the context of (i) 70\% ($\pm 2\%\text{-units}$ depending on the classifier) of relevant trajectory points being predicted as being in LoS conditions and (ii) point-wise error metrics being highly affected by the accuracy of preceding trajectory points.


\FloatBarrier
\subsection{Storage and Memory Usage}
\Cref{tab:resource-constraints} presents model storage sizes and peak memory usages. Clearly, both XGBoost models were exceedingly compact in both metrics. Both REMnet models were also compact, needing less than 10\,kB (XGBoost) or 25\,kB (REMnet) of storage. 

\begin{table}[!tbh]
    \centering
    \caption{Model storage sizes and peak memory usage given in kB.}
    \label{tab:resource-constraints}
    \setlength{\tabcolsep}{7pt}
    \renewcommand{\arraystretch}{1.25}
    \small
    \begin{tabular}{|c c|c c|} \hline
     {Model} & {Task} & Storage & Memory (RAM) \\ \hline \hline
    \multirow{2}{*}{XGBoost} & Classification   & 6.8   & 0.004 \\
                            & Regression        & 2.1   & 0.004 \\ \hline \hline
    \multirow{2}{*}{REMnet} & Classification    & 14.1  & 13.0 \\
                            & Regression        & 10.5  & 10.3 \\ \hline
    \end{tabular}
\end{table} 

\section{Discussion} \label{sec:discussion}
With regards to estimating RSS-dependent bias, we observed unwanted environmental influence in the collected data, and found that correcting this bias improved range errors slightly in LoS conditions on the ranging dataset. However, the correction still improved positioning in several locations in the static setting (\cref{fig:pos-eval}).  Furthermore, the discrepancy between the estimator and data at the calibrated 12.00\,m range indicate the possibility of problems with the referencing data even at short ranges, where no clear oscillation was present. 

With regards to task-wise performance metrics of trained models, NLoS classifiers performed reasonably well, while range error estimation proved difficult, as indicated by poor $R^2$-scores and substantial improvements to ranging accuracy being constrained to NLoS conditions. The trained models proved very compact both in terms of storage size and memory usage, and especially the XGBoost model pair is expected to be suitable on constrained devices. 

The modest results in range error mitigation are, for instance, influenced by the amount of training data and the small baseline error scale. Datasets, such as \citet{bregar2023indoor, stocker2021performance}, have typical range errors much exceeding those in our forest datasets, meaning they have larger margins for corrective improvement. In addition, these larger and environmentally more varied datasets are better suited for supervised training in tasks with known challenges in generalization. 

Despite challenges in estimating range error, positioning metrics still improved with error correction in the static experimental evaluation. With correction, overall ranging accuracy improved by 17--19\% (RMSE) and 21--23\% (MAE), and positioning accuracy improved by similar extents. Here, visual inspection indicated that many positive NLoS detections were motivated based on test site tree positions. In the dynamic setting, mitigation improved accuracy to similar, although slightly smaller, extents. 

In the ablation results, NLoS-EC obtained substantial ranging improvements in NLoS conditions. Conversely, LoS-EC contributed more to overall improvements in both ranging and positioning, which was partly because both metrics were heavily affected by LoS-exchanges. Still, correcting errors in both LoS- and NLoS-cases yielded the best results, with NLoS-EC providing tangible improvements. 

The employed approach to CIR-based range error mitigation had limitations mainly related to the amount of training data. This affects generalization ability of trained models, as its range error profile and environment-specific properties guide training. In our datasets, the small range error scale implied small expected margins for ranging improvement, warranting a forest-specific approach.

\section{Conclusion} \label{sec:conclusions}
In this paper, we collected data in a forest environment and used that to train and evaluate models to (i) detect NLoS conditions and (ii) estimate range error based on the CIR. In addition, we also approached estimating RSS-dependent range error in LoS conditions for the DW1000 transceiver. 

We found that the trained NLoS classifiers performed reasonably well, while range error estimation based on the CIR proved difficult for both models. In spite of this, the detection and correction mitigation strategy improved positioning accuracy by 20--27\% depending on the metric and tag dynamics. Notably, the corrective performance also generalized well to a forest test site separate from that where model training data was collected. That is, the models obtained similar relative improvements in the dynamic and static positioning evaluations. Trained models were compact both in terms of storage and memory usage, proving suitability to resource-constrained applications. More broadly, we demonstrated that error mitigation approaches -- previously applied in indoor UWB positioning -- can be extended to a forest environment.

\ifblind
\else
{
\section*{Acknowledgments}
\noindent
The authors are grateful for the contributions of 
Harri Kaartinen (FGI) for collecting and sharing the test site point cloud (\cref{sec:test-site}) 
and 
Lassi Ruoppa (FGI) for performing point cloud segmentation and tree position and height estimation on the same point cloud.

This paper extends the work presented in \citet{seppala2026thesis}.
This work was supported by the fund granted by the Research Council of Finland (RCF) through the Academy Research Fellowship project EATP4Plots (No.368564).
}%
\fi




\bibliographystyle{elsarticle-harv}
\bibliography{bibliography}
\end{document}